\documentclass[aps,prb,twocolumn,superscriptaddress,showpacs,longbibliography]{revtex4-2}
\usepackage{amsmath,amssymb,bm,graphicx,xcolor}
\usepackage[colorlinks=true,allcolors=blue]{hyperref}
\newcommand{\VB}{V_{\mathrm B}^{-}}

\begin{document}
\title{Hyperfine-gated dipolar relaxation of boron-vacancy ensembles in hBN}

\author{Juan M. Florez}
\email{jflorezu.docente@ucen.cl}
\affiliation{Facultad de Ingenier\'ia y Arquitectura, Universidad Central de Chile, Avenida Santa Isabel 1186, Santiago 8330601, Chile}
\author{J. Restrepo}
\affiliation{Grupo de Magnetismo y Simulaci\'on G+, Instituto de F\'isica, Universidad de Antioquia, A.A. 1226, Medell\'in, Colombia}
\author{Eric Su\'arez Morell}
\affiliation{Grupo de Simulaciones, Departamento de F\'isica, Universidad T\'ecnica Federico Santa Mar\'ia, Valpara\'iso, Chile}

\begin{abstract}
Broadband relaxometry of negatively charged boron vacancies ($\VB$) in hexagonal boron nitride has resolved a sharp rise of the longitudinal relaxation rate below $\sim$10\,mT and a stretched-exponential recovery that single-center phonon theory does not produce. We show that the $\VB$ ensemble is in a regime opposite to that of nitrogen-vacancy ensembles in diamond: the nitrogen hyperfine coupling exceeds the inter-defect dipolar coupling by more than an order of magnitude, all centers share the $c$ axis, and the layers are quasi-two-dimensional. Low-field cross-relaxation is then gated by the nuclear configuration of each pair and dominated by double-quantum ($S^+S^+$) dipolar terms, resonant in the secular limit when $2\gamma_eB=-A(M_i+M_j)$, with a parameter-free zero-field enhancement of the pair rate over its plateau of 7 (3D) or 10 (2D) in the idealized secular limit. Exact electron--nuclear calculations establish the pair spectrum; an ensemble kinetics built on electron-only rates with secular hyperfine shifts and annealed nuclear sampling, benchmarked against exact open-system dynamics of pairs and small clusters, accounts for the measured rates and the position of the low-field fall at 15--100\,K with one fixed fraction of fast-relaxing centers, the phonon rate fixed by the high-field data and the total background fitted at the low-field plateau, while underestimating the width of the feature by 1--1.5\,mT. Controls show that the feature disappears without the $S^+S^+$ term. At the 150\,ppm density prior the stretched recovery is not reproduced: within the annealed transport model the tested microscopic disorder is averaged over an estimated mixing length of 20--50\,nm, which suggests inhomogeneity on larger scales; at 68\,ppm, a density reported for other samples, the refitted model reaches the measured exponent at the cost of the rates. We predict a narrower feature in h$^{10}$B$^{15}$N, a depth maximal near 150\,ppm, its suppression in few-layer flakes, and an approximately $1/\cos\theta$ broadening when the field is tilted by $\theta$ from the $c$ axis.
\end{abstract}
\maketitle

\section{Introduction}
Optically addressable $\VB$ centers are the most studied spin defects in hexagonal boron nitride (hBN) \cite{Gottscholl2020,Ivady2020}. Because they can be created in thin, transferable layers, they are attractive as proximal quantum sensors \cite{Gong2024,Biswas2026,Melendez2026}, and their spin-lattice relaxation time $T_1$ fixes both the sensing bandwidth and the ultimate limit of their coherence. For relaxometry the relevant regime is the low field, below $\sim$10\,mT, where zero-field and weak-field protocols operate and where the analogous features of nitrogen-vacancy ensembles have been analyzed \cite{Dhungel2023}, and it is precisely there that $T_1$ of $\VB$ ensembles is shortest and least understood.

The data that constrain this regime have accumulated over the last two years and come from different samples and techniques. Solanki \emph{et al.} measured the ensemble relaxation rate $\Gamma=1/T_1$ of a He$^+$-implanted natural-hBN flake from 0 to 7\,T and from 15 to 250\,K \cite{Solanki2026}. Below 40\,mT the rate at 50\,K rises from a plateau of $5.5$\,ms$^{-1}$ (its value at 15--20\,mT) to $9.2$\,ms$^{-1}$ at zero field, the rise being confined to $B\lesssim10$\,mT, and the same feature appears at 100\,K with a smaller relative height (ratio 1.4 against 1.7). The absolute zero-field excess, $\Gamma(0)$ minus the plateau, grows with temperature even though the ratio decreases. Moreover, the recovery is a stretched exponential whose exponent $\beta$ is 0.64 at 15\,K and 30\,mT and approaches 0.9 only above 150\,K.

Gong \emph{et al.} resolved the nitrogen hyperfine structure of the same implantation recipe in natural hBN and in isotopically purified h$^{10}$B$^{15}$N, with $|A|=48.3$ and 65.9\,MHz, line widths of 95 and 55\,MHz, echo times of 87 and 186\,ns, and $T_1=0.63$ and 1.00\,ms at 10\,K, respectively (natural hBN first in each pair) \cite{Gong2024}. Single-spin relaxometry with a nitrogen-vacancy (NV) probe located the $\VB$ transitions through four NV--$\VB$ cross-relaxation fields, estimated densities of 30--220\,ppm for a heavier implantation (He$^+$ at 30\,keV and 50\,ions/nm$^2$), and showed that only 3--9\% of the vacancies are in the spin-active negative charge state, a population that electrostatic gating shifts by about 30\% \cite{Melendez2026}; these observations motivate, without establishing, the minority of charge-unstable centers that act as fast-relaxing sinks in the model below. At room temperature, where phonons dominate, the ensemble $T_1$ of h$^{10}$B$^{15}$N falls monotonically with the neutron dose, from 17.5 to 2.6\,$\mu$s, while every recovery remains exponential \cite{Lacaze2026}, and few-layer flakes combine a short $T_1$ of unclear origin with a spin coherence that is insensitive to the surface \cite{CluaProvost2026}.

On the theory side, a first-principles acoustic-phonon calculation reproduces the high-field ($\gtrsim1.8$\,T) data without adjustable parameters but deviates in the low-field regime, where its authors note that additional channels, including cross-relaxation, lie outside their framework \cite{Adhikary2026}. The spin--phonon rates of the polytypes \cite{Estaji2025}, the nuclear-spin-mediated relaxation of a single center \cite{Cholsuk2025}, the decoherence of a single center in its nuclear bath \cite{Tarkanyi2025}, the temperature dependence of its hyperfine parameters \cite{Dmitrieva2025} and the single- and double-quantum phonon rates \cite{Liu2025,Xie2026} are all single-center results, in which the interaction between $\VB$ centers was deliberately left out. The nuclear-spin-mediated rate, in particular, grows with the field toward the ground-state anticrossing, which is the opposite of the measured trend below 10\,mT, and its authors note that their low-field values are the least reliable because the $|{+1}\rangle$ sublevel is omitted \cite{Cholsuk2025}. At room temperature, finally, a double-quantum driving study found the single-quantum rate of a micrometer-thick proton-irradiated flake independent of the field between 0 and 11\,mT within 2\% \cite{Ru2026}. The intra-center $|{+1}\rangle\leftrightarrow|{-1}\rangle$ rate of the same sample rises weakly toward zero field, an effect attributed to electric-field and strain noise. In addition, surface electric noise has been identified for shallow centers \cite{Zhou2026}.

The low-field feature and the stretched recovery are therefore the two observations that no single-center theory has produced quantitatively (the nuclear-spin model of Ref.~\cite{Cholsuk2025} yields mildly nonexponential decays, with exponents of 0.9--1, and no low-field rise), and Ref.~\cite{Solanki2026} attributes the first to resonant cross-relaxation between proximal defects without a model for it. In NV ensembles in diamond, analogous zero-field features are attributed to dipolar cross-relaxation among differently oriented centers and to short-lived ``fluctuator'' centers \cite{Jarmola2012,Mrozek2015,Dhungel2023}, with double-flip ($S^+S^+$) processes identified as an additional zero-field channel \cite{PelletMary2022}, and stretched exponentials follow from disorder averaging over randomly placed fluctuators \cite{Choi2017,Davis2023}. In those studies, however, the hyperfine structure is washed out by inhomogeneous broadening and is neglected. The $\VB$ ensemble is in a qualitatively different regime. (i) The three nearest-neighbor nitrogen nuclei, already resolved in hyperfine-level models of $\VB$ polarization \cite{Lee2025PRL}, shift each transition by $AM_i$ with $|A|\approx48$\,MHz ($^{14}$N) or 66\,MHz ($^{15}$N) \cite{Gong2024}, whereas inter-defect dipolar couplings at the reported densities \cite{Gong2024,Melendez2026} are of order 1\,MHz for typical neighbors. (ii) All centers share the $c$ axis, so the orientational crossings that dominate in NV ensembles are absent. (iii) Implanted $\VB$ layers are thin, which makes the geometry quasi-two-dimensional \cite{Davis2023,Lee2026transport}.

Here we show that, in this regime, the low-field cross-relaxation is \emph{gated by the nuclear configuration} of each pair and \emph{dominated by double-quantum dipolar terms}. We derive the resonance conditions, compute the cross-relaxation spectrum with exact electron--nuclear pair Hamiltonians, embed it in a disorder-averaged ensemble kinetics validated against exact quantum dynamics, and compare with the measured field and temperature dependence after fixing the phonon contribution from the high-field data \cite{Solanki2026,Adhikary2026}. The result is a parameter-sparse, falsifiable account of the low-field regime with predictions for isotope-engineered, density-varied, thickness-varied and field-tilted samples. The paper is an interpretation of published data: every Hamiltonian parameter is a measured constant, a published calculated tensor or an adopted disorder distribution, as Sec.~II specifies, no new first-principles calculations are performed, and the \emph{ab initio} treatment of the phonon and hyperfine sectors is deferred to future work. The complementary problem of layer-dependent nuclear-spin decoherence is treated in Ref.~\cite{Florez2026}. Section~II sets up the model and the selection rule, Sec.~III the numerical methods, Sec.~IV the results in the order single center, pair, validation, ensemble and predictions, and Sec.~V the scope of the description. The Supplemental Material (SM)~\cite{SM} gives the convergence tests, the sensitivity to the density prior and to the spatial extent of the spin density, the analysis of the stretch exponent and a description of the programs.

\section{Model}
\begin{figure*}[!tp]
\centering\includegraphics[width=0.9\textwidth]{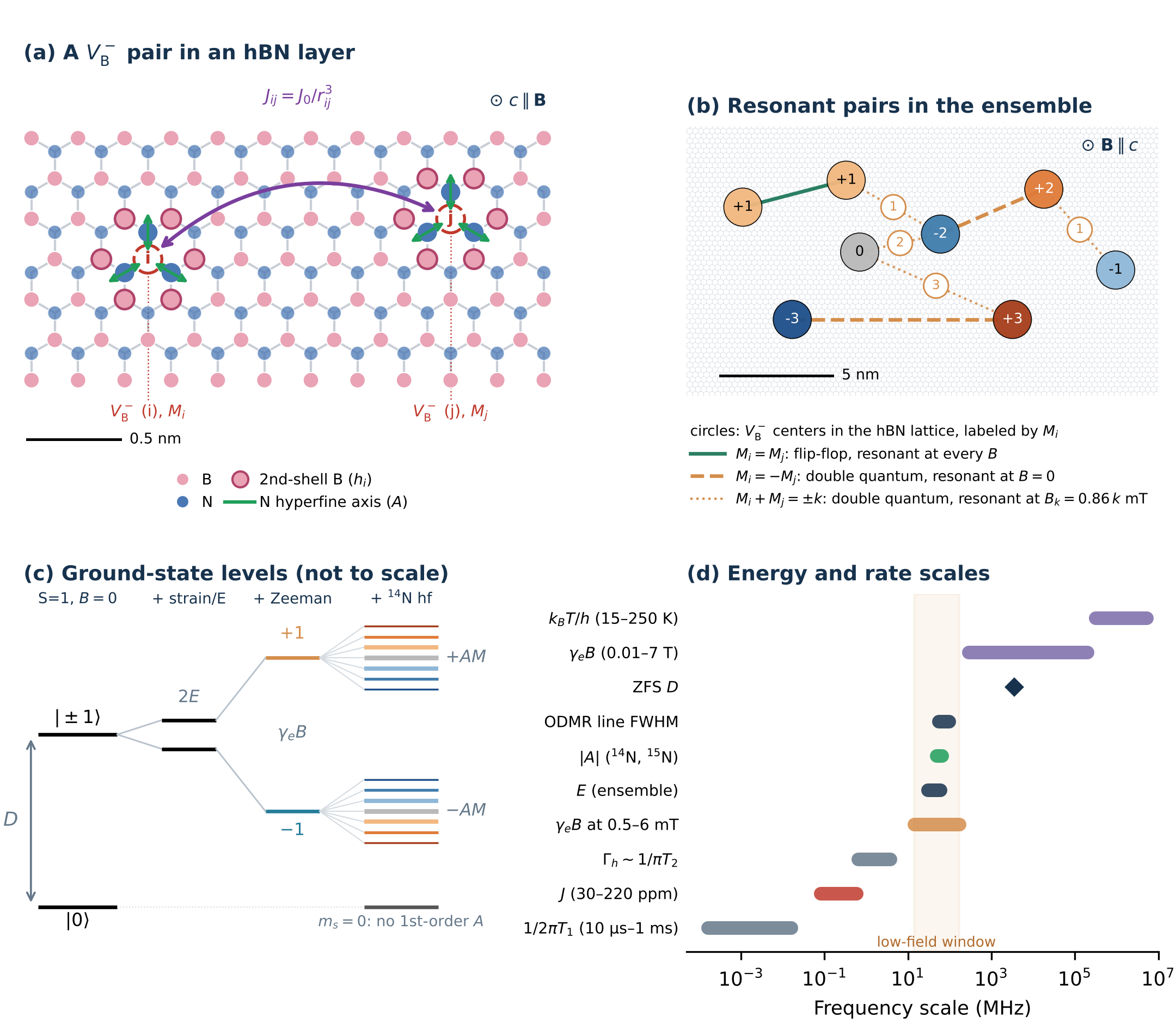}
\caption{\textbf{System and energy scales.} (a) Two $\VB$ centers $i$ and $j$ in an hBN layer (top view, $c\parallel\mathbf B$ out of plane), coupled by $J_{ij}=J_0/r_{ij}^3$; the separation is shortened for display (mean nearest-neighbor distance $\approx2.7$\,nm in bulk and $\approx9.5$\,nm in a layer at 150\,ppm). Boron (pink) and nitrogen (blue) sites; each center has three first-shell nitrogen nuclei with in-plane principal hyperfine axes along the dangling bonds (green), whose configuration defines $M_i$, and second-shell boron nuclei that set the residual field $h_i$. (b) The selection rule, drawn for eight centers placed closer than the mean spacing so that resonant pairs can be shown. Each center carries $M_i=\sum m_I$ of its three $^{14}$N nuclei (weights $1{:}3{:}6{:}7{:}6{:}3{:}1$), which shifts its $0\to\pm1$ transitions by $\pm AM_i$; equal-$M$ pairs exchange polarization through the flip-flop term at every field and opposite-$M$ pairs through the double-quantum term at zero field (solid and dashed, in the $h_i=0$ limit), and a pair with $M_i+M_j=\pm k$ becomes double-quantum resonant at $B_k=0.86\,k$\,mT (dotted), the comb that sets the width of the feature. (c) Ground-state levels with $D$, $E$, the Zeeman shift and the $\pm AM$ hyperfine fans (schematic). (d) Energy and rate scales (MHz, log scale) from Refs.~\cite{Solanki2026,Gong2024,Melendez2026,Biswas2026}; the band marks the low-field window where $\gamma_eB$ is comparable to $|A|$ and to the line widths while $J$ is two orders of magnitude smaller. Schematic and literature values only.}
\label{fig:system}
\end{figure*}

Figure~\ref{fig:system} summarizes the system: the local structure of a $\VB$ center and its hyperfine-coupled nuclei (a), an implanted ensemble at a representative density in which each center carries a quasi-static nitrogen configuration $M$ (b), the ground-state level structure (c), and the hierarchy of energy and rate scales that defines the regime studied here (d).

\subsection{Single center}
Each center $i$ is described by
\begin{equation}
\begin{split}
\frac{H_i}{h}={}&D S_z^2+\tfrac{E_i}{2}\big(e^{-2i\alpha_i}S_+^2+e^{2i\alpha_i}S_-^2\big)\\
&+(\gamma_e B+h_i) S_z
+\sum_{k=1}^{3}\bm S\cdot\mathbf A_k\cdot\bm I_k+H_Q/h ,
\end{split}
\label{eq:single}
\end{equation}
with $D\simeq3.48$\,GHz and $\gamma_e=28$\,MHz/mT. We take the nitrogen hyperfine tensors $\mathbf A_k$ and quadrupole terms $H_Q$ from published spectroscopy \cite{Gong2024,Melendez2026} and published tensors \cite{Ivady2020}, so that no new first-principles calculations are performed. The transverse splitting $E_i$ has a center-specific magnitude and in-plane axis $\alpha_i$, sampled as a Gaussian of mean 50 and standard deviation 15\,MHz (absolute value) with a uniformly random in-plane axis, consistent with the published response of $\VB$ to nearby charges \cite{Kim2026charge} and with the measured ensemble value $|E|\approx50$\,MHz \cite{Gottscholl2020}; the residual random field $h_i$ (MHz) represents the boron hyperfine shells and other quasi-static inhomogeneity and is drawn from the published outer-shell tensors (Sec.~III); all terms of Eq.~(\ref{eq:single}) are in frequency units with dimensionless spin operators. In the secular limit the $0\leftrightarrow\pm1$ transition frequencies are $\nu_{\pm}=D\pm\sqrt{(\gamma_eB+AM_i+h_i)^2+E_i^2}$, where $M_i=\sum_k m_{I,k}$ has multinomial weights $(1,3,6,7,6,3,1)/27$ for $^{14}$N and $(1,3,3,1)/8$ for $^{15}$N.

\subsection{Pair cross-relaxation}
\begin{figure*}[t]
\centering\includegraphics[width=0.95\textwidth]{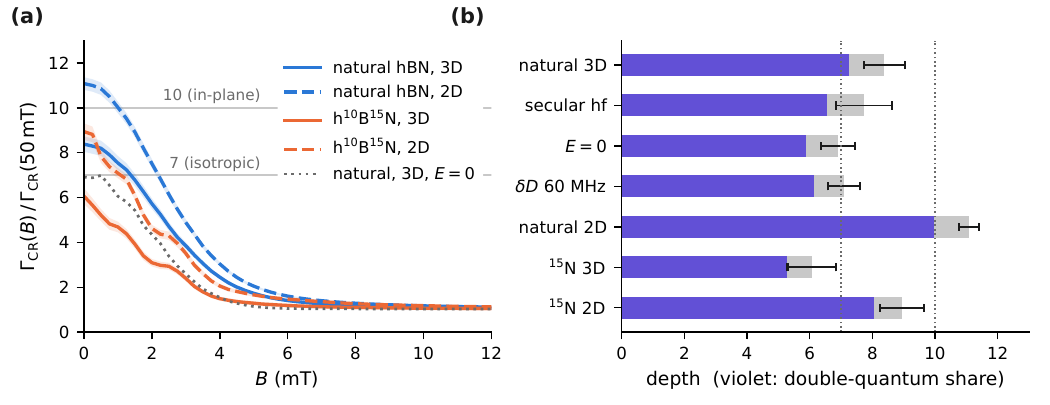}
\caption{\textbf{Hyperfine-gated pair cross-relaxation.} (a) Disorder-averaged pair rate $\Gamma_{\rm CR}(B)$ normalized to its value at 50\,mT, from exact single-center eigenstates with the published hyperfine tensors \cite{Ivady2020}, residual fields from the outer shells, $E=50\pm15$\,MHz with random axis and $\Gamma_h=3.7$\,MHz (natural) or 1.7\,MHz (h$^{10}$B$^{15}$N) from the measured echo times \cite{Gong2024}, for natural hBN (blue) and h$^{10}$B$^{15}$N (orange) in isotropic (solid) and in-plane (dashed) geometry; bands are standard deviations over 200 bootstrap resamples of the 300 pairs. The dotted line is natural hBN with $E=0$, and the horizontal guides mark the analytic depths 7 and 10 of Sec.~II. (b) Depth $\Gamma_{\rm CR}(0)/\Gamma_{\rm CR}(50\,{\rm mT})$ for the cases of (a) and for the controls (secular hyperfine, $E=0$, 60\,MHz inhomogeneity of $D$); the violet part of each bar is the double-quantum share, defined by removing the $S^+S^+$ term on identical samples.}
\label{fig:pair}
\end{figure*}

The dipolar interaction between centers separated by $r_{ij}\hat{\bm n}$ is $H_{ij}^{\rm dd}/h=(J_0/r_{ij}^3)\,\bm S_i\cdot(\mathbf 1-3\hat{\bm n}\hat{\bm n})\cdot\bm S_j$ with $J_0=52$\,MHz\,nm$^3$, $\mathbf 1$ the identity and $\hat{\bm n}\hat{\bm n}$ the dyadic of the unit vector. Writing it in the standard alphabet, the flip-flop term $-\tfrac14(1-3\cos^2\vartheta)(S_i^+S_j^-+{\rm h.c.})$ couples $|0,+1\rangle\leftrightarrow|+1,0\rangle$ and $|0,-1\rangle\leftrightarrow|-1,0\rangle$, while the double-quantum term $-\tfrac34\sin^2\vartheta\,e^{-2i\phi}S_i^+S_j^++{\rm h.c.}$ couples $|0,-1\rangle\leftrightarrow|+1,0\rangle$ (and its conjugate $|0,+1\rangle\leftrightarrow|-1,0\rangle$), where $\vartheta$ and $\phi$ are the polar angles of $\hat{\bm n}$ with respect to the $c$ axis (the symbol $\theta$ is reserved for the tilt of $\bm B$ from $c$ in Sec.~IV.E). Throughout, ``double-quantum'' refers to this pair term, in which each center makes a single-quantum transition and the pair changes $m_s$ by two; it is distinct from the intra-center $|{+1}\rangle\leftrightarrow|{-1}\rangle$ relaxation of Refs.~\cite{Xie2026,Ru2026}, which does not change the $|0\rangle$ population measured by all-optical relaxometry. For $\bm B\parallel c$ the double-quantum pair term is resonant when
\begin{equation}
2\gamma_eB=-A\,(M_i+M_j),
\label{eq:resonance}
\end{equation}
in the secular limit with $E_i=h_i=0$. In general the condition is energy conservation between the exact pair states, $E^{(i)}_{u_i}-E^{(i)}_0=E^{(j)}_{u_j}-E^{(j)}_0$ for the states connected by the matrix element $C_{u_iu_j}$ of Eq.~(\ref{eq:pairrate}); with $E=0$ it reads $D_i-D_j+2\gamma_eB+A(M_i+M_j)+h_i+h_j=0$ for the double-quantum channel and $D_i-D_j+A(M_i-M_j)+h_i-h_j=0$ for the flip-flop channel (the $D_i-D_j$ term vanishes for a common $D$ and is what the $\delta D$ control of Fig.~\ref{fig:pair} probes), so the residual fields detune the two channels through $h_i+h_j$ and $h_i-h_j$, respectively, and the transverse splittings $E_i$, $E_j$ shift and mix the branches. Note that the two transitions of a resonant double-quantum pair lie on the same side of $D$ (both at $D+|\delta|$ or both at $D-|\delta|$, with $\delta_i=\gamma_eB+AM_i+h_i=-\delta_j$), not on opposite branches. The secular resonances lie at $B_k=k|A|/2\gamma_e$ with integer $k=|M_i+M_j|\le6$ ($^{14}$N) or $\le3$ ($^{15}$N): $B_k\approx0.86\,k$\,mT ($^{14}$N) or $1.18\,k$\,mT ($^{15}$N), with weights given by the self-convolution of the $M$ distribution, broadened by $h_i$ and $E_i$. Because the reduced spin matrix elements of the two channels are equal (both $2$ for spin-1 ladder operators), the ratio of channel strengths is set by the angular coefficients alone: the isotropic average gives $\langle\tfrac{9}{16}\sin^4\vartheta\rangle/\langle\tfrac1{16}(1-3\cos^2\vartheta)^2\rangle=6$, and in-plane pairs ($\vartheta=\pi/2$) give $9$. The double-quantum channel therefore dominates the zero-field rate and is strongest in thin layers. The single-quantum flip-flop channel ($M_i=M_j$) remains resonant at all fields and sets the plateau above the feature.

A parameter-free statement follows. For any distribution of $M$ symmetric under $M\to-M$, the fraction of pairs satisfying the double-quantum condition at $B=0$ ($M_i=-M_j$) equals the fraction satisfying the flip-flop condition ($M_i=M_j$), both being $\sum_M w_M^2$ ($0.19$ for $^{14}$N, $0.31$ for $^{15}$N). In the secular limit with $E=0$ the ratio of the zero-field rate to the high-field plateau is therefore exactly $1+\langle\mathrm{DQ}\rangle/\langle\mathrm{FF}\rangle=7$ for isotropic and $10$ for in-plane geometry, independent of $A$ and of the isotope, and independent of a common shift of $D$ and of any broadening that affects the two channels identically. This is an idealized limit ($E_i=h_i=0$, $D_i=D$): $A$ and the isotope set the \emph{width} of the feature, while $E_i$, $h_i$ and an inhomogeneous $D$ modify the depth, as Fig.~\ref{fig:pair}(b) shows (7.7 in the secular limit with the full disorder, 7.1 with $\delta D=60$\,MHz, 8.4 with the measured $E$). A finite $E$ mixes the $|\pm1\rangle$ states and changes the depth in either direction: the $E$-split eigenstates carry both $m_s=+1$ and $-1$ amplitudes, so that the double-quantum term connects every branch of one center to every branch of the other and adds zero-field pathways, but a center-to-center spread of $E$ also detunes pairs at $B=0$, where the resonance involves the $E$-split branches. The $S_zS_\pm$ terms remain inactive, since $\langle0|S_z|u\rangle=0$ for the $E$-mixed states and acquires only a second-order hyperfine amplitude; they contribute 0.2\% of the zero-field pair rate with or without $E$. Because the $|\pm1\rangle$ states are no longer eigenstates when $E\sim|A|$, the contribution of a single channel is not uniquely defined at $B\approx0$. Throughout, we therefore define the ``double-quantum share'' operationally, as the reduction of the rate when the $S_i^+S_j^+$ term is removed from Eq.~(\ref{eq:pairrate}) on identical disorder realizations.

The pair rate for a polarized center $i$ and a partner $j$ in an excited eigenstate is
\begin{equation}
W_{ij}=\frac{J_0^2}{r_{ij}^6}\sum_{u_i,u_j}|C_{u_iu_j}(\hat{\bm n})|^2\,\frac{4\pi\,\Gamma_{h}}{\Gamma_{h}^2+(\nu_{u_i}-\nu_{u_j})^2},
\label{eq:pairrate}
\end{equation}
with all frequencies ($J_0/r^3$, $\nu$, $\Gamma_h$) in ordinary frequency units; with Hz the rate $W$ is in s$^{-1}$, and with MHz, as used throughout, it is in $\mu$s$^{-1}$. Here $\nu_{u}$ is the transition frequency of eigenstate $u$, $C_{u_iu_j}=\langle u_i,0|\bm S_i\cdot(\mathbf 1-3\hat{\bm n}\hat{\bm n})\cdot\bm S_j|0,u_j\rangle$ is the dimensionless dipolar matrix element between the two-center product states built from the exact single-center eigenstates, and $\Gamma_h$ is the homogeneous half-width of the pair resonance, i.e., the sum of the single-center half-widths at half-maximum, $1/(2\pi T_2)$ each, which for two identical centers with echo time $T_2$ gives $1/(\pi T_2)$. The frequencies $\nu_{u_i}$ and $\nu_{u_j}$ are those of the $0\to u$ transitions of the two centers for the nuclear configuration in which each is found, and the sum over $u_i$, $u_j$ runs over the landing states with the thermal weights of the partner and the multinomial weights of the nuclear configurations. Table~\ref{tab:notation} collects the symbols used throughout. For $\Gamma_h\to0$ the pair exchanges polarization coherently, with the amplitude $4J^2/(\Delta^2+4J^2)$ of the familiar two-level problem; a finite $\Gamma_h$ turns this reversible exchange into an irreversible rate, and its temperature dependence couples to the phonon sector.

\begin{table}[t]
\caption{Symbols used in the text. Rates of the ensemble are quoted in ms$^{-1}$, pair and sink rates in $\mu$s$^{-1}$, and frequencies in MHz.}
\label{tab:notation}
\vspace{0.9em}
\footnotesize
\setlength{\tabcolsep}{4pt}
\begin{ruledtabular}
\begin{tabular}{lp{0.66\columnwidth}}
$D$, $E_i$, $\alpha_i$ & zero-field splitting; transverse splitting and its in-plane axis for center $i$ \\
$A$, $M_i$, $w_M$ & nitrogen hyperfine constant; configuration $\sum_k m_{I,k}$ of center $i$; its weight \\
$h_i$ & residual field of the outer shells and other inhomogeneity \\
$\nu_u$ & transition frequency $|0\rangle\to|u\rangle$ of a center \\
$J_0/r_{ij}^3$, $\Gamma_h$ & dipolar coupling; homogeneous half-width \\
$W_{ij}$, $\Gamma_{\rm CR}(B)$ & pair rate, Eq.~(\ref{eq:pairrate}); its disorder average \\
$f$, $\gamma_f$ & fraction and relaxation rate of the fast centers (sinks) \\
$\Gamma_{\rm bg}$, $\Gamma^{\rm ph}$, $\Gamma^{\rm fl}$ & background rate; its phonon and fluctuator parts \\
$\Gamma(B)$, $\beta$ & ensemble rate $1/T_1$; stretch exponent of the decay \\
depth, $B_{1/2}$ & $\Gamma(0)/\Gamma(25\,{\rm mT})$; field at half of the zero-field excess \\
$\mathcal{D}$, $\ell_D$ & diffusion constant and diffusion length of an excitation \\
\end{tabular}
\end{ruledtabular}
\end{table}

\begin{figure*}[t]
\centering\includegraphics[width=0.95\textwidth]{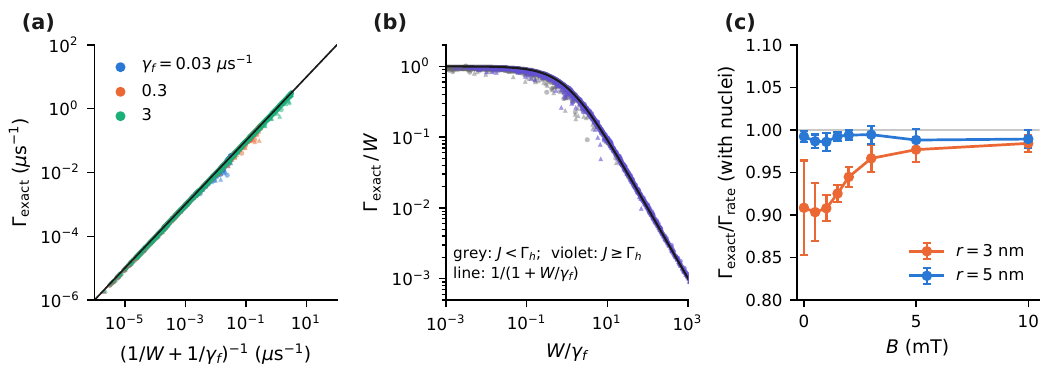}
\caption{\textbf{Exact pair dynamics versus the rate description.} (a) Relaxation rate of the polarized center from the exact pair Liouvillian against the series law $(1/W+1/\gamma_f)^{-1}$, for 7200 disorder realizations of electron-only pairs (240 pairs, five fields; circles $^{14}$N, triangles $^{15}$N) at three sink rates; the line is the identity. (b) Ratio of the exact rate to the golden-rule rate $W$ as a function of $W/\gamma_f$; the line is $1/(1+W/\gamma_f)$. Grey points have $J<\Gamma_h$, violet points $J\ge\Gamma_h$. (c) Ratio of the exact rate to the rate equation when the three $^{15}$N nuclei of the polarized center are included explicitly (72-dimensional pair, $\gamma_f=1\,\mu$s$^{-1}$), for three disorder samples at $r=3$ and 5\,nm.}
\label{fig:val}
\end{figure*}

\begin{figure*}[t]
\centering\includegraphics[width=0.95\textwidth]{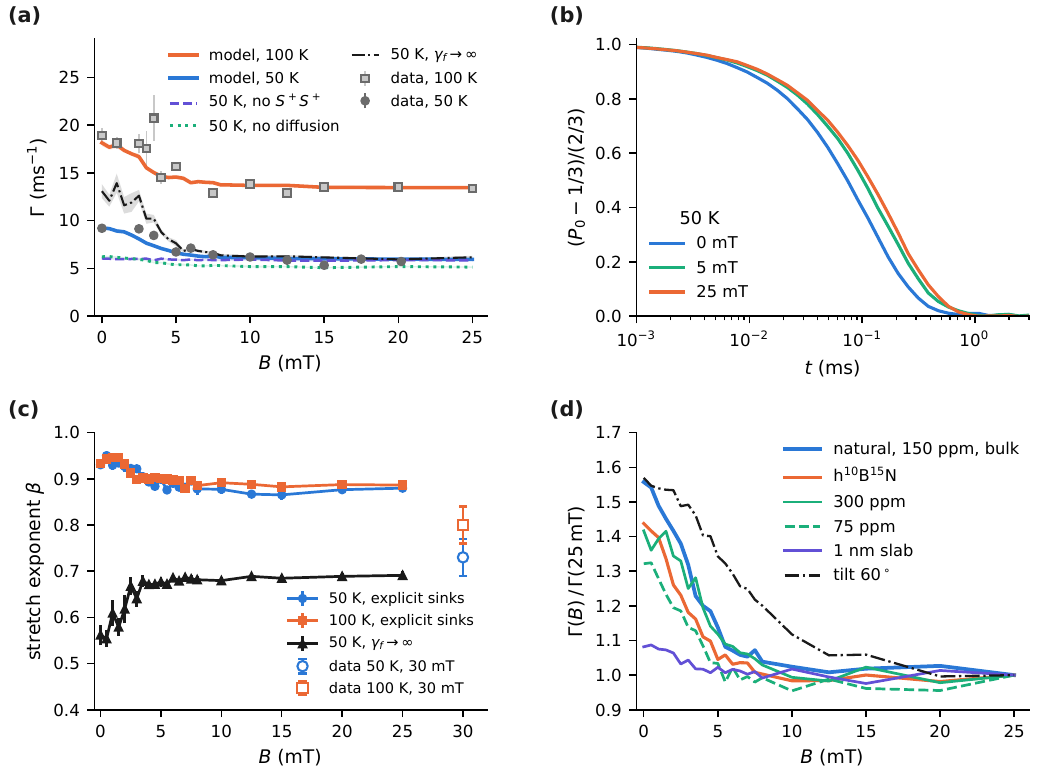}
\caption{\textbf{Ensemble kinetics and comparison with experiment.} (a) Relaxation rate from the kinetic Monte Carlo (1500 centers, 150\,ppm, $f=0.03$; 16 realizations, bands: standard deviation over 50 bootstrap resamples of the realizations) at 50\,K ($\gamma_f=0.3\,\mu$s$^{-1}$, $\Gamma_{\rm bg}=4.2$\,ms$^{-1}$) and 100\,K ($\gamma_f=0.5\,\mu$s$^{-1}$, $\Gamma_{\rm bg}=11$\,ms$^{-1}$), with the data of Ref.~\cite{Solanki2026} digitized from their Fig.~2(b) (grey; error bars are the larger of the published value and 0.25\,ms$^{-1}$; the 30\,mT point of Table~\ref{tab:grid} lies outside the plotted range). The three 50\,K controls use the same realizations and background: $S^+S^+$ term removed, transfers among slow centers removed, and sinks with $\gamma_f\to\infty$. (b) Normalized $|0\rangle$ population at 50\,K and 0, 5 and 25\,mT. (c) Stretch exponent of the ensemble decay, with the values measured at 30\,mT and 50 and 100\,K (open symbols, from Fig.~4 of Ref.~\cite{Solanki2026}). (d) Predictions at the 50\,K parameters (eight realizations), normalized to the 25\,mT rate: h$^{10}$B$^{15}$N, 75 and 300\,ppm, a 1\,nm slab, and a field tilted by 60$^\circ$ from the $c$ axis.}
\label{fig:ens}
\end{figure*}

\subsection{Ensemble kinetics and phonons}
Both resonant dipolar channels retained here conserve the number of centers in $|0\rangle$: a flip-flop or a double flip moves an excitation between two centers but does not create or destroy one (the $|0,0\rangle\leftrightarrow|{\pm1},{\pm1}\rangle$ parts of $S_i^+S_j^++{\rm h.c.}$ are detuned by $\approx2D$ and are dropped). Cross-relaxation therefore contributes to the ensemble $T_1$ only through transfer to centers that relax independently, as in NV ensembles \cite{Jarmola2012,Choi2017}. The identity of these sinks is constrained by the spectrum itself. A spin-$\tfrac12$ impurity is never resonant with the $0\leftrightarrow\pm1$ transitions at low field ($D=3.48$\,GHz) and acts only through its broadband noise, which is flat below $\sim$50\,mT for the $\tau_c\sim100$\,ps bath inferred at high field \cite{Solanki2026}. A feature whose width is set by $|A|$ requires the fast partners to be $\VB$ centers themselves, plausibly centers whose charge state is unstable, a possibility suggested, though not demonstrated, by the few-percent negatively charged fraction and its sensitivity to gating found in single-spin relaxometry \cite{Melendez2026}.

Centers are placed at random in a slab of thickness $L$ at the density $n_{\rm V}$ of occupied boron sites; a fraction $f$ are fast-relaxing (rate $\gamma_f$), representing centers near charge traps or interfaces \cite{Melendez2026,Zhou2026}. Site populations obey the classical master equation
\begin{equation}
\begin{split}
\dot p_{i}^{0}={}&-\sum_{j}\sum_{u,u'}W_{ij}^{uu'}\big(p_i^{0}p_j^{u'}-p_i^{u}p_j^{0}\big)\\
&+\sum_b\big(\Gamma^{\rm ph}_{0\leftarrow b}p_i^b-\Gamma^{\rm ph}_{b\leftarrow 0}p_i^0\big),
\end{split}
\label{eq:master}
\end{equation}
written for the $|0\rangle$ population (the excited-state equations follow analogously), with channel-resolved pair rates $W_{ij}^{uu'}$ from Eq.~(\ref{eq:pairrate}). In the simulations the phonon term is replaced by a thermalization of each center at the background rate $\Gamma^{\rm bg}_i$, and by $\gamma_f$ in addition for the fast-relaxing fraction $f$, so that an isolated center returns to the thermal populations at the rate $\Gamma^{\rm bg}_i$ and the measured $1/T_1$ corresponds directly to it. The equation is solved as a stochastic process on the joint configurations, not in the factorized form written here. The single-center background rate $\Gamma^{\rm bg}_i$ collects the phonon channel \cite{Solanki2026,Adhikary2026,Xie2026} and the broadband paramagnetic-fluctuator term with correlation time $\tau_c\sim100$\,ps that Ref.~\cite{Solanki2026} infers at high field, both of which are flat below $\sim$50\,mT. We take the rate measured at 1.8\,T at each temperature, where the fluctuator term has been suppressed \cite{Solanki2026}, as an empirical reference for the phonon part; only the total $\Gamma^{\rm bg}$ enters the comparison with the data, and the split into phonon and broadband parts (Table~\ref{tab:params}) is indicative, since the phonon rate at the zero-field transitions need not equal that at 1.8\,T \cite{Adhikary2026}. The fluctuator part depends on the distance of each center to the nearest paramagnetic defects and is therefore distributed over the ensemble, $\Gamma^{\rm fl}_i\propto\sum_k r_{ik}^{-6}$ over randomly placed fluctuators, with its typical value as the only adjusted quantity. Disorder averaging of $\exp(-\sum_kr_{ik}^{-6}t)$ gives $\beta=d/6$ in the static limit \cite{Choi2017}, whereas hyperfine-gated spin diffusion among matching centers and the homogeneous phonon factor $e^{-\Gamma^{\rm ph}t}$ drive $\beta$ toward 1. The stretch exponent is therefore an \emph{output} of the competition between these terms, not a fit parameter, and it is compared with experiment as such.

The hyperfine field $AM_i$ is defined only while the electron is in $|\pm1\rangle$; in $|0\rangle$ the first-order hyperfine field vanishes and the nuclei see only the quadrupole interaction, a negligible nuclear Zeeman term and the second-order coupling through the electron. Whether $M_i$ is a quenched label of each center (conserved nuclear state while in $|0\rangle$) or is re-sampled from the multinomial weights at every $0\to\pm1$ transfer (nuclear state scrambled while in $|0\rangle$) leaves the pair resonance condition unchanged, although the ensemble transport and recovery can depend on it. It changes the gated diffusion from site percolation among same-$M$ centers to a random walk in which the excitation carries its $M$ and is accepted with probability $w_M$. The exact single-center calculation of Sec.~IV.A shows that the $|0\rangle$-manifold eigenstates are far from $I_z$ eigenstates, so that the second case is the natural approximation, and the ensemble kinetics below is built on it as an annealed-nuclear approximation. Its exactness would require a nuclear memory time shorter than the residence time in $|0\rangle$, which the second-order splitting of 17\,MHz (60\,ns) against residence times of microseconds makes plausible but which is not demonstrated here.

\section{Numerical methods and validation}
The parameters of the model fall into four classes, and we keep the distinction throughout. Fixed from published spectroscopy and published tensors are $D$, $\gamma_e$, the hyperfine and quadrupole tensors, the outer-shell residual fields, $J_0$, $\Gamma_h$ and the $E$ distribution; constrained by the high-field data is the phonon part of the background at each temperature; fitted to the low-field data are the sink strength $f\gamma_f$ (with $f$ fixed at 0.03 once its degeneracy with $\gamma_f$ is established) and the total background $\Gamma_{\rm bg}$, two numbers per temperature; and scanned, never fitted, are the density, $r_{\min}$, $\Gamma^{\rm fl}$ and the log-normal sink width of the tests in Sec.~IV.D and the SM. The pair-level enhancement of 7 or 10 belongs to the first class and is the only quantity we call parameter-free; the ensemble predictions of Sec.~IV.E use the fitted values held fixed.

Five calculations, of increasing size, connect the single-center Hamiltonian to the measured ensemble. All use Eq.~(\ref{eq:single}) with the published parameters of Sec.~II, and no quantity is adjusted at this stage. (i) We diagonalize each center exactly together with its three first-shell nitrogen nuclei (dimension 81 for $^{14}$N and 24 for $^{15}$N), which yields the transition frequencies and the vector matrix elements between the $|0\rangle$ manifold, whose nuclear states are maximally mixed, and the $|\pm1\rangle$ manifolds. This step is checked against the secular line positions and multinomial intensities, against the measured hyperfine splittings \cite{Gong2024}, and against the four NV--$\VB$ cross-relaxation fields of Ref.~\cite{Melendez2026}. (ii) Pair rates follow from Eq.~(\ref{eq:pairrate}) with these exact matrix elements and the full dipolar tensor, while the spectrum $\Gamma_{\rm CR}(B)$ is obtained by direct Monte Carlo sampling of the quenched disorder, i.e., the residual field $h_i$ drawn from the published hyperfine tensors of the outer shells \cite{Ivady2020}, the transverse splitting $E_i$ with its axis, and the pair orientation, with bootstrap uncertainties. The double-quantum share is defined by removing the $S^+S^+$ term on identical samples.

(iii) We validate the rate description against exact Lindblad dynamics of a pair including the nuclei, with the partner coupled to a relaxing bath, which also quantifies the weight of pairs with $J_{ij}>\Gamma_h$; the pair Liouvillian is built explicitly and solved with the linear-algebra routines of SciPy~\cite{Virtanen2020}, and the solver is benchmarked against the master-equation solver of QuTiP~\cite{Johansson2012,Johansson2013,Lambert2026} on identical operators, with which it agrees to better than $10^{-11}$ in the population $P_0(t)$ (SM, Sec.~VI and Fig.~S1). (iv) The ensemble is simulated by rejection-free kinetic Monte Carlo~\cite{Bortz1975,Gillespie1976,Gillespie1977} of Eq.~(\ref{eq:master}) for 1500 centers placed at random in a periodic box or slab at the boron-site density (positions continuous, minimum separation 0.25\,nm), with 8--16 disorder realizations. Each realization carries its own residual fields $h_i$, splittings $E_i$ and axes, positions and sink assignment. Its rate tables are computed as in (ii) but with the electron-only eigenstates of each center in the secular hyperfine field $h_i+AM_i$, with $E_i$, its axis and, for tilted fields, the full vector Zeeman term $\gamma_e\bm B\cdot\bm S$ diagonalized exactly. This is the secular limit of Sec.~IV.B, whose pair depth is 7.7 against 8.4 with the full tensors, so the transverse hyperfine components, whose measured and calculated values differ \cite{Gong2024}, are absent from the ensemble calculation, and the 10\% difference of that one pair observable is the only measure we have of their effect; nuclear configurations are re-sampled at every transfer (annealed-nuclear approximation, Sec.~II.C), and fast-relaxing centers act as sinks.

The state of the system is the list of electron eigenstates and nuclear configurations of all centers, the events are the pair transfers of Eq.~(\ref{eq:master}), in which the polarized center lands in one of its $2\times7$ (or $2\times4$) excited eigenstates with a probability proportional to the corresponding term of Eq.~(\ref{eq:pairrate}) while its partner returns to $|0\rangle$, and the thermalization jumps at $\Gamma^{\rm bg}_i$ and $\gamma_f$, which reset a center to its infinite-temperature populations ($k_BT\gg hD$); the waiting time between events is drawn from the exponential distribution of the total rate and one event is selected with probability proportional to its rate, so that the chain samples the master equation exactly and the only discretization is the time grid on which $P_0(t)$ is recorded. 

Without the rate cap, the stationary distribution of the chain is the product over centers of $\pi(0)=\tfrac13$ and $\pi(u,M)=w_M/3$, i.e., uniform over the microscopic nuclear states and not over the stored labels $(u,M)$, and the transfer rates satisfy detailed balance with respect to it, $\pi(A)q_{AB}=\pi(B)q_{BA}$, because the rate from $(0,(v,N))$ to $((u,M),0)$ carries the factor $w_M$ and the reverse rate the factor $w_N$ of a common symmetric kernel (SM, Sec.~V); the cap on the bond rate breaks this balance on the capped bonds, so the production chain has a slightly different stationary law, quantified there. We start from all centers in $|0\rangle$. For the uncapped generator, linearity makes the normalized recovery independent of the initial state only within the one-parameter family $\pi+a\,[p_{\rm full}(0)-\pi]$, which does not contain a partially polarized product state, so we have checked the latter directly on the production chain: at 50\,K a product state with $P_0(0)=0.6$ gives, at 0 and 25\,mT, the same normalized recovery as the fully polarized start to within 2--3\% in $\Gamma$ and 0.02 in $\beta$, with pointwise differences within about two standard errors of 16 realizations (SM, Sec.~V).

Each center keeps a neighbor list within 8\,nm (minimum image), only the two centers that changed and their neighbors are updated after an event, and the per-center rate sums give the next selection, so that the cost of the rate update after an event is independent of the system size; the rate of a pair is capped at $W_{\rm cap}=3\,\mu$s$^{-1}$ because strongly coupled pairs equilibrate at the rate of their sink however often the excitation moves between them, an approximation whose tested effect on the ensemble rates is 3--4\% between caps of 1 and 10\,$\mu$s$^{-1}$ (SM, Sec.~I). The ensemble rate $\Gamma=1/T_1$ and the exponent $\beta$ at each field are obtained from a stretched-exponential fit of the realization-averaged recovery between 3\% and 97\% of its range, with uncertainties from a bootstrap over the realizations; the complete description of the algorithm is given in Sec.~V of the SM. The homogeneous width $\Gamma_h$ is kept at its 10\,K value at all temperatures, which is justified a posteriori: the ensemble rates change by about 5\% at most when $\Gamma_h$ is varied between 2.5 and 5.5\,MHz (SM, Sec.~I), because $\Gamma_h$ is much smaller than the inhomogeneous width and cancels in the plateau.

(v) Exact Lindblad dynamics of clusters of three and four centers on the same geometries, obtained with the same benchmarked solver, provides the acceptance test of (iv). All programs are written in Python on NumPy~\cite{Harris2020} and SciPy~\cite{Virtanen2020}, the kinetic Monte Carlo kernel is compiled with Numba~\cite{Lam2015}, and the figures are drawn with Matplotlib~\cite{Hunter2007}; the programs are listed in Sec.~VI of the SM. Convergence with respect to cutoff radius, system size, rate cap and number of realizations is given in Sec.~I of the SM.

\section{Results}
\subsection{Single center and the nuclear configuration}
We first verify the single-center description, since the resonance condition of Eq.~(\ref{eq:resonance}) rests on it. With the published tensors \cite{Ivady2020}, the exact diagonalization reproduces the seven $^{14}$N lines with the multinomial intensities and a spacing of 47.3\,MHz, within 2\% of the measured 48.3\,MHz \cite{Gong2024}. The transverse hyperfine components shift the centroid of the $0\to+1$ manifold by $+9.0$\,MHz ($+6.4$\,MHz for $^{15}$N), which is a second-order effect of order $A_{\rm bond}^2/D$. For h$^{10}$B$^{15}$N, the same Hamiltonian places the four NV--$\VB$ cross-relaxation fields of Ref.~\cite{Melendez2026} with the correct spacing (12.5 versus 13\,G) and a common offset of 5\,G, which corresponds to a sample-dependent shift of $D$ by $+29$\,MHz when the NV and $\VB$ transitions move in opposite senses with the field, $\delta D=2\gamma_e\,\delta B$.

The same calculation settles a point that the secular picture cannot. Inside the $|0\rangle$ manifold the first-order hyperfine field vanishes, but the three nuclei are coupled to each other through the electron at second order, which spreads the 27 nuclear levels over 17\,MHz (8.5\,MHz for $^{15}$N). This coupling mixes the product states $|m_1m_2m_3\rangle$ strongly: the largest overlap of an eigenstate with any product state is 0.21 on average for $^{14}$N (0.49 at most, for the fully polarized configurations), whereas the quadrupole term (0.79\,MHz) plays no role. For $^{15}$N, with only eight nuclear states, the mixing is weaker (mean 0.44, up to 0.86 for the fully polarized states). Therefore, $M$ is a good label only while a center is in $|\pm1\rangle$; we re-sample it from the multinomial weights at every transfer into an excited state, on a time scale of microseconds that is much shorter than $T_1$; the stronger mixing of the $^{14}$N ground manifold motivates this annealed sampling more strongly for that isotope, but the calculation does not establish a complete loss of nuclear memory between transfers for either isotope. The resonance condition is unaffected, since each transfer still lands on a definite $M$, but the gated diffusion of Sec.~II is an annealed rather than a quenched process, and we treat it as such below.

\subsection{Cross-relaxation spectrum and the zero-field feature}
Figure~\ref{fig:pair}(a) shows the disorder-averaged pair spectrum $\Gamma_{\rm CR}(B)$, normalized to its plateau at 50\,mT, for natural hBN and h$^{10}$B$^{15}$N in isotropic (3D) and in-plane (2D) geometry. We obtain it from the exact single-center eigenstates, with the residual field $h_i$ drawn from the published outer shells (six $^{11}$B/$^{10}$B at $A_{zz}=-4.61$\,MHz, six N at 4.49\,MHz, and weaker shells \cite{Ivady2020}), $E_i=50\pm15$\,MHz with a random in-plane axis, and $\Gamma_h=3.7$\,MHz (natural) and 1.7\,MHz (h$^{10}$B$^{15}$N) from the measured echo times of 87 and 186\,ns \cite{Gong2024}. The shells alone give residual widths of 35\,MHz (natural) and 28\,MHz (h$^{10}$B$^{15}$N), so that the measured line widths of 95 and 55\,MHz \cite{Gong2024} must contain a comparable contribution from the $E$ distribution and from strain or charge inhomogeneity. For natural hBN the zero-field rate exceeds the plateau by a factor $8.4\pm0.7$ in 3D and $11.1\pm0.3$ in 2D, the half-width at half-maximum is 2.5\,mT, and the operational double-quantum share is 0.86 at $B=0$ and 0.78 at 2.5\,mT.

The depth follows the idealized secular reference value of Sec.~II, derived for $E=0$, a common $D$, symmetric nuclear populations and the Lorentzian broadening adopted there. With $E=0$ it is $6.9\pm0.6$, i.e., the analytic value 7, even in the presence of the full shell disorder, while an additional inhomogeneity of $D$ of 60\,MHz leaves it at $7.1\pm0.5$ and the secular hyperfine limit (the first-shell tensors reduced to their $A_{zz}$ components, everything else unchanged) gives $7.7\pm0.9$. The increase to 8.4 has two sources of comparable size in the stored pair spectra: with the measured $E$ the zero-field double-quantum rate is 10\% larger than at $E=0$, because the $E$-mixed branches open additional resonant pathways, and the plateau is 11\% smaller, because the center-to-center spread of $E$ detunes the flip-flop pairs that carry it; the $S_zS_\pm$ terms contribute 0.2\% in both cases [Fig.~\ref{fig:pair}(b)]. For h$^{10}$B$^{15}$N the depth at $E=0$, $7.9\pm0.9$, is compatible within the uncertainties with the secular value $6.3\pm1.1$, but the measured $E$ lowers it to $6.1\pm0.8$ (3D) instead of raising it. With only four hyperfine lines spaced by 66\,MHz, the $E_i\neq E_j$ detuning of the zero-field resonance outweighs the gain from the $S_zS_\pm$ terms, so the finite-$E$ correction is of either sign and the depth stays within 25\% of the bound for both isotopes.

The width, on the other hand, follows the hyperfine comb: for h$^{10}$B$^{15}$N the half-width shrinks to 1.5\,mT. At equal density the absolute plateau rate of h$^{10}$B$^{15}$N is 1.72 times larger than that of natural hBN. This factor is not the product of the resonant fraction ($0.31/0.19=1.62$) and of the homogeneous widths ($3.7/1.7=2.2$). Because $\Gamma_h$ is much smaller than the residual inhomogeneous width, it drops out of the plateau, which is then proportional to $\sum_Mw_M^2$ divided by the residual width; the ratio of residual widths (35/28\,MHz) gives $1.62\times1.25=2.0$, reduced to 1.72 by the $E$ mixing. Accordingly, changing $\Gamma_h$ from 1.7 to 3.7\,MHz alters the h$^{10}$B$^{15}$N plateau by only 3\%.

\subsection{Validation of the rate description}
We check the golden-rule rates of Eq.~(\ref{eq:pairrate}) against the exact Liouvillian dynamics of a pair in which the partner relaxes at a rate $\gamma_f$, over 7200 disorder realizations (240 pairs per isotope, three sink rates and five fields) that span $r=1.5$--8\,nm, $\gamma_f=0.03$--3\,$\mu$s$^{-1}$ and $B=0$--10\,mT [Figs.~\ref{fig:val}(a,b)]. The exact rate is defined as the inverse of the integrated lifetime of the polarized center, $\tau=\tfrac32\int_0^\infty[P_0(t)-\tfrac13]\,dt$, which coincides with the decay rate for an exponential recovery. In the weak-coupling regime ($W\ll\gamma_f$, $J<\Gamma_h$) this rate equals the rate-equation value to about 1\% (median ratio 0.989 for both isotopes), which also fixes the normalization of Eq.~(\ref{eq:pairrate}). When the transfer rate approaches or exceeds the relaxation rate of the partner, the exact rate saturates: the ratio to the golden-rule value falls to 0.76, 0.28 and 0.036 for $W/\gamma_f\approx0.3$, 3 and 30, respectively. This bottleneck is captured by the series law $\Gamma^{-1}=W^{-1}+\gamma_f^{-1}$, which is the integrated-lifetime identity of a two-site exchange, with a median accuracy of 0.2\% and an interquartile range of 0.99--1.00 in every regime, including the coherent one ($J\ge\Gamma_h$), in which the pair simply equilibrates at the rate of its sink. Including the three $^{15}$N nuclei of the polarized center explicitly (72-dimensional pair) changes the exact rate by less than 1\% at $r=5$\,nm and by 1--9\% at $r=3$\,nm, most at zero field [Fig.~\ref{fig:val}(c)], so the annealed nuclear structure of Sec.~IV.A does not invalidate the rate description either.

Beyond pairs, we compare the kinetic Monte Carlo with the exact Liouvillian dynamics of clusters of three and four centers (120 and 72 random clusters within boxes of 6--6.5\,nm, one sink each) on identical positions and fields. For the three-center clusters the normalized $|0\rangle$ population of the Monte Carlo deviates from the exact curve by at most 0.041 (median over clusters) and 0.058 (90th percentile), and 96\% of the clusters stay within 0.1 up to the end of the decay; for the four-center clusters the median ratio of the mean lifetimes is 1.06, rising to 1.14 for clusters whose closest pair is below 2\,nm, where the coherent regime makes the rate description about 10\% too slow. Three-body resonances therefore do not alter the kinetics at the level of accuracy needed here.

\subsection{Ensemble dynamics and comparison with experiment}
Figure~\ref{fig:ens} summarizes the kinetic Monte Carlo of Eq.~(\ref{eq:master}) for 1500 centers at 150\,ppm, which is the density estimated for the implantation recipe shared by the samples of Refs.~\cite{Gong2024,Solanki2026} (He$^+$, 3\,keV, 1\,ion/nm$^2$). The sinks relax explicitly at $\gamma_f$, and a field-independent background $\Gamma_{\rm bg}$ represents the phonon and broadband contributions below 30\,mT. A scan over $f=0.01$--0.1, $\gamma_f=0.1$--3\,$\mu$s$^{-1}$ and $\Gamma_{\rm bg}=3.5$--5.5\,ms$^{-1}$ at 50\,K shows that the product $f\gamma_f\approx0.01\,\mu$s$^{-1}$ is constrained by the data to within a factor of two. Along this line $f$ and $\gamma_f$ are degenerate, so we fix $f=0.03$ hereafter and refine only the two rates. With $\gamma_f=0.30\,\mu$s$^{-1}$ and $\Gamma_{\rm bg}=4.2$\,ms$^{-1}$, 16 disorder realizations give $\Gamma(0)=9.22\pm0.22$\,ms$^{-1}$ against the measured 9.20\,ms$^{-1}$, and a plateau of $5.94\pm0.07$\,ms$^{-1}$ at 25\,mT against 5.5--6.0\,ms$^{-1}$ at 15--20\,mT. Throughout, we call \emph{depth} the ratio $\Gamma(0)/\Gamma(25\,{\rm mT})$ of an ensemble curve, in analogy with the pair-level depth of Sec.~IV.B, and \emph{half-point} $B_{1/2}$ the field at which half of the zero-field excess has disappeared.

Table~\ref{tab:grid} compares the model with the data point by point at the measured fields. The residuals are systematic rather than random. The model lies 1.1\,ms$^{-1}$ below the data at 2.5 and 3.5\,mT, i.e., its feature is about 1\,mT narrower than measured (half-point 3.2\,mT against $\approx4.5$\,mT), and it lies 1.0\,ms$^{-1}$ above the 30\,mT point, where the measured rate already decreases toward its 1.8\,T minimum while the background is taken as field independent. With an uncertainty of 0.25\,ms$^{-1}$ per point and the two adjusted rates, $\chi^2$ per degree of freedom is 7.0 over the twelve points, or 5.9 without the 30\,mT point that lies outside the stated window. The model thus accounts for the height, the plateau and the position of the fall of the feature, but not for its exact width. Even so, this width is well beyond that of the pair spectrum of Fig.~\ref{fig:pair}(a), whose half-width is 2.5\,mT. The non-monotonic pair of data points at 5--6\,mT is present in the published figure and is not a digitization artifact.

Two features of the fit are worth stating in words. The ensemble response is sub-linear in $W$ because the sinks saturate, which broadens the feature from the 2.5\,mT of the pair spectrum toward the measured width, in accordance with the pair-level bottleneck of Sec.~IV.C. The background must lie at 4--4.5\,ms$^{-1}$ rather than at the plateau value, because the hyperfine-gated flip-flop channel itself supplies $\approx1.7$\,ms$^{-1}$ of the plateau. The stretch exponent of these decays is 0.93 at zero field and 0.87--0.88 at 10--25\,mT, i.e., close to exponential; we return to its comparison with experiment below.

Three controls on the same realizations and the same background identify the ingredients [Fig.~\ref{fig:ens}(a)]. Removing the $S^+S^+$ term suppresses the feature completely (depth 1.03 instead of 1.55), removing the transfers among slow centers reduces it to 1.21 and lowers the plateau to 5.1\,ms$^{-1}$, and replacing the explicit sinks by sinks with $\gamma_f\to\infty$ deepens it to 2.1 while lowering the stretch exponent from $\beta\approx0.9$ to 0.56--0.69 [Fig.~\ref{fig:ens}(c)]. A 15\,nm slab, which corresponds to the implanted layer, is indistinguishable from the bulk at this density.

We describe the temperature dependence with the same $f$ and the same rate tables, by letting only $\gamma_f$ and $\Gamma_{\rm bg}$ vary. At 100\,K, $\gamma_f=0.5\,\mu$s$^{-1}$ and $\Gamma_{\rm bg}=11$\,ms$^{-1}$ give $\Gamma(0)=18.1\pm0.3$\,ms$^{-1}$ and $\Gamma(25\,{\rm mT})=13.4\pm0.2$\,ms$^{-1}$ against the measured 18.9 and 13.3\,ms$^{-1}$ (Table~\ref{tab:grid}). The residuals follow the same pattern as at 50\,K, with the model below the data at 2.5--3.5\,mT (by 1.1--2.4 standard deviations; the 3.5\,mT point carries a published uncertainty of 2.4\,ms$^{-1}$) and at 5\,mT, above the data at 7.5 and 30\,mT, and within the uncertainties elsewhere, and $\chi^2$ per degree of freedom is 2.9 with the published uncertainties. Table~\ref{tab:params} collects the parameters at the four temperatures. At 15 and 30\,K only the zero-field and 30\,mT rates are available \cite{Solanki2026}. There, $\gamma_f=0.10$ and $0.15\,\mu$s$^{-1}$ with $\Gamma_{\rm bg}=3.2$ and 2.2\,ms$^{-1}$ give $\Gamma(0)=5.30\pm0.28$ and $5.37\pm0.3$\,ms$^{-1}$ against the measured 5.25 and 5.71\,ms$^{-1}$, and $\Gamma(30\,{\rm mT})=4.33\pm0.16$ and $3.69\pm0.1$\,ms$^{-1}$ against 4.10 and 3.60\,ms$^{-1}$. The sink rate therefore grows from 0.10 to 0.50\,$\mu$s$^{-1}$ between 15 and 100\,K, approximately as $T^{0.8}$, whereas the pair rates $W_{ij}$ are temperature independent. The feature height $\Delta\Gamma(0)$ is thus set by the relaxation of the minority centers rather than by the dipolar coupling, which is why it increases with temperature although the hyperfine gating does not change. Comparing the background with the 1.8\,T rate of the same sample (Table~\ref{tab:params}) shows that the low-field background is dominated at low temperature by the broadband fluctuator contribution, which is flat below 30\,mT, and that the phonon contribution takes over above 50\,K.

\begin{table}[t]
\caption{Model and measured rates (ms$^{-1}$) at the fields of Ref.~\cite{Solanki2026}, Fig.~2(b). The model values are the 16-realization curves of Fig.~\ref{fig:ens}(a) evaluated at the same fields; the data are digitized values with an uncertainty of 0.25\,ms$^{-1}$ or the published error bar, whichever is larger.}
\label{tab:grid}
\vspace{0.9em}
\footnotesize
\setlength{\tabcolsep}{3pt}
\begin{ruledtabular}
\begin{tabular}{ccc|ccc}
\multicolumn{3}{c|}{50\,K} & \multicolumn{3}{c}{100\,K} \\
$B$ (mT) & data & model & $B$ (mT) & data & model \\
\hline
0 & 9.20 & 9.22 & 0 & 18.9 & 18.1 \\
2.5 & 9.14 & 8.08 & 1 & 18.1 & 17.9 \\
3.5 & 8.45 & 7.37 & 2.5 & 18.1 & 16.7 \\
5 & 6.72 & 6.64 & 3 & 17.5 & 15.5 \\
6 & 7.12 & 6.39 & 3.5 & 20.7 & 15.0 \\
7.5 & 6.42 & 6.33 & 4 & 14.5 & 14.6 \\
10 & 6.19 & 6.12 & 5 & 15.7 & 14.6 \\
12.5 & 5.86 & 6.03 & 7.5 & 12.9 & 14.0 \\
15 & 5.33 & 6.01 & 10 & 13.8 & 13.7 \\
17.5 & 5.97 & 6.00 & 12.5 & 12.9 & 13.7 \\
20.2 & 5.72 & 5.80 & 15 & 13.5 & 13.5 \\
30 & 5.00 & 6.03 & 20 & 13.5 & 13.5 \\
 & & & 25 & 13.3 & 13.4 \\
 & & & 30 & 12.9 & 13.6 \\
\end{tabular}
\end{ruledtabular}
\end{table}

\begin{table}[t]
\caption{Parameters of the ensemble model at the four temperatures. Fixed: $f=0.03$, 150\,ppm, $\Gamma_h=3.7$\,MHz and all Hamiltonian parameters. Adjusted per temperature: $\gamma_f$ and $\Gamma_{\rm bg}$. The phonon part $\Gamma^{\rm ph}$ is the rate measured at 1.8\,T \cite{Solanki2026} and the broadband part is $\Gamma_{\rm bg}-\Gamma^{\rm ph}$. Last column: measured points and $\chi^2$ per degree of freedom with 0.25\,ms$^{-1}$ (or the published error, if larger) per point; at 15 and 30\,K only the zero-field and 30\,mT rates exist.}
\label{tab:params}
\vspace{0.9em}
\footnotesize
\setlength{\tabcolsep}{3.5pt}
\begin{ruledtabular}
\begin{tabular}{lccccc}
$T$ (K) & $\gamma_f$ ($\mu$s$^{-1}$) & $\Gamma_{\rm bg}$ & $\Gamma^{\rm ph}$ & broadband & $n$, $\chi^2/{\rm dof}$ \\
 & & (ms$^{-1}$) & (ms$^{-1}$) & (ms$^{-1}$) & \\
\hline
15 & 0.10 & 3.2 & 0.77 & 2.4 & 2, --- \\
30 & 0.15 & 2.2 & 1.0 & 1.2 & 2, --- \\
50 & 0.30 & 4.2 & 2.2 & 2.0 & 12, 7.0 \\
100 & 0.50 & 11 & 6.8 & 4.2 & 14, 2.9 \\
\end{tabular}
\end{ruledtabular}
\end{table}

The stretch exponent is where the model and the data part. At 25--30\,mT the simulations give $\beta=0.94$, 0.92, 0.88 and 0.89 at 15, 30, 50 and 100\,K, whereas the measured values at 30\,mT, read from Fig.~4(a) of Ref.~\cite{Solanki2026}, are 0.64, 0.69, 0.73 and 0.77--0.84 at the same temperatures, rising to 0.9 only above 150\,K, and at 30\,K they scatter between 0.6 and 0.85 across 20--50\,mT \cite{Solanki2026}. The discrepancy is not a matter of the sink parameters. Replacing the homogeneous background by a dipolar bath of randomly placed paramagnetic fluctuators, $\Gamma^{\rm fl}_i\propto\sum_kr_{ik}^{-6}$ (SM, Sec.~IV), reproduces the feature without any explicit sink, because the centers nearest to a fluctuator become the fast partners, and the bath alone would give $\beta=0.65$--0.75 for isolated centers; yet the full simulation returns $\beta=0.90$, and a log-normal spread of the explicit sink rates with $\sigma_{\ln}=1$--2 leaves $\beta$ at 0.88--0.96 as well, while it only weakens the feature. 

The reason is the hyperfine-gated transfer itself. An excitation visits several centers before it decays, over an estimated mixing length $\ell_D=\sqrt{6\mathcal{D}T_1}\approx20$--50\,nm at 150\,ppm, where $\mathcal D$ is the local jump-rate estimate of the SM (Sec.~IV) rather than a transport coefficient measured from trajectories, and this averages the tested rate disorder on shorter scales. Within the annealed transport model at this density, the measured $\beta<0.8$ at low temperature therefore suggests rate variations on scales larger than $\ell_D$, and of a quantity on which the rate depends strongly. A depth profile of the $\VB$ density does not suffice (SM, Sec.~IV), whereas a depth-dependent background, from the proximity of the surface \cite{Zhou2026} or from the damage profile of the implantation, or lateral variations within the laser spot would; none of these is resolved by the present model. Two features of the data support this reading: $\beta$ is 0.76 at 15\,K even at 7\,T, where neither cross-relaxation nor the fluctuator noise contributes, so the single-center phonon rate is itself inhomogeneous at low temperature; and $\beta$ approaches 1 as the Raman process, which involves thermal phonons insensitive to the local environment, takes over.

We therefore do not claim the stretch exponent at the density of the prior; within its assumptions the model points to mesoscopic rather than microscopic disorder, an inference that is not unique without an independent density measurement, and predicts that $\beta$ should rise toward 1 in uniformly doped bulk samples at equal density. The statement depends on the density, however: at 68\,ppm, a density reported for other samples, the refitted model gives $\beta=0.71$--0.78 at 50\,K and 0.78--0.81 at 100\,K, close to the measured values, because the shorter estimated mixing length averages less of the disorder, but with the refitted sinks the 50\,K rates fall to 8.5 and 5.1\,ms$^{-1}$ against the measured 9.2 and 5.5--6.0 and the feature becomes narrower still, so the agreement in $\beta$ at 68\,ppm is not a joint resolution of the comparison (SM, Sec.~II). A room-temperature dose series in neutron-irradiated h$^{10}$B$^{15}$N, in which $T_1$ falls from 17.5 to 2.6\,$\mu$s while every recovery stays exponential, with $\beta=0.99\pm0.05$ at the highest dose \cite{Lacaze2026}, is consistent with this averaging, although at room temperature a uniform phonon rate gives the same exponential, so the observation does not discriminate. Its authors reject a static fluctuator picture, which would give $\beta=1/2$ or $1/3$, on the same grounds. The dose-dependent reduction of $T_1$ itself, by 330\,ms$^{-1}$, is far larger than the transfer-limited contribution of the present mechanism on the plateau, which is bounded by $f\gamma_f$ and amounts to 1--2\,ms$^{-1}$ at 50\,K, so the mechanism as fitted at 50\,K does not account for that reduction; this cross-sample, cross-temperature comparison is qualitative, since the sink rates vary with temperature, and it does not bound the mechanism at room temperature without matched-temperature parameters.

The 10\,K isotope comparison of Ref.~\cite{Gong2024} ($T_1=1.00$\,ms in h$^{10}$B$^{15}$N versus 0.63\,ms in natural hBN) is treated as a constraint rather than as a test, because the field is not reported and, although an implantation-based concentration of about 150\,ppm is given for the recipe, the spin-active density of each compared flake is not independently established. At the 15\,K parameters the cross-relaxation channel contributes at most 2.1\,ms$^{-1}$ of the 5.3\,ms$^{-1}$ zero-field rate and about 1\,ms$^{-1}$ of the plateau, i.e., 40\% and 20\% of the total. Moreover, the ensemble simulation for h$^{10}$B$^{15}$N at matched density gives the same zero-field rate within 4\% (Sec.~IV.E). Removing a channel that carries 20--40\% of the rate would lengthen $T_1$ by 25--67\%, so the rate budget alone does not exclude the measured factor of 1.6; the matched-density simulation does, since the hyperfine comb of $^{15}$N changes the zero-field rate by less than 4\%. Within the model the factor of 1.6 would then require additional differences, such as the boron shell, which changes together with the nitrogen isotope in the two samples compared, whose nuclear moments and quadrupole couplings differ between $^{10}$B and $^{11}$B and enter the single-center channels \cite{Cholsuk2025}, or from a lower defect density in the isotopically purified flake.

\subsection{Predictions}
Having fixed the parameters at 50\,K, we now change one property of the sample at a time [Fig.~\ref{fig:ens}(d)], so that each curve is a prediction for a controlled experiment rather than a fit. The reference has depth 1.56 and $B_{1/2}=3.2$\,mT. For h$^{10}$B$^{15}$N the half-point moves to 2.6\,mT, the depth decreases to 1.44 and the plateau rises by 6\%, while the zero-field rate is unchanged within 3\%. The narrowing follows the hyperfine comb, as at the pair level, but the pair-level prediction of a larger rate is absorbed by the sink bottleneck. The 1.7 times larger pair rates only saturate the sinks earlier, which is why the plateau rather than the zero-field rate responds to the isotope. The density dependence shows the same saturation. At 75 and 300\,ppm the zero-field rate is 6.8 and 11.5\,ms$^{-1}$ and the plateau 5.1 and 8.1\,ms$^{-1}$. The excess $\Delta\Gamma(0)$ thus grows from 1.7 to 3.3\,ms$^{-1}$ between 75 and 150\,ppm and then stays near 3.3\,ms$^{-1}$, whereas the plateau keeps growing with the flip-flop channel. The relative depth is therefore maximal, 1.56, near the density of the measured samples and falls to 1.32 and 1.42 on either side, with $B_{1/2}$ between 2.8 and 3.9\,mT. The stretch exponent at the plateau is lowered from 0.91 to 0.85 as the density is reduced toward the static-disorder limit.

The thickness dependence is the strongest prediction. At the same volume density, a 3\,nm slab retains a depth of 1.24 and a 1\,nm slab only 1.08, with the plateau reduced to 5.0 and 4.5\,ms$^{-1}$. The number of partners within 8\,nm is reduced from about 18 in the bulk to fewer than 2 in a single layer, and the larger in-plane depth of the pair spectrum (Sec.~IV.B) cannot compensate for the missing partners. With the background, the sink distribution and the other microscopic inputs held fixed, the zero-field feature of Ref.~\cite{Solanki2026} thus requires an implanted layer thicker than a few nanometers, which is consistent with the 42\,nm flake used; the 1\,nm slab is a thin-slab extrapolation of the geometric model beyond the validity window of Sec.~V. It should be strongly suppressed in few-layer flakes at equal density, while the stretch exponent drops to 0.83--0.86.

The same geometric cutoff of the partner shell has been observed in the coherence of few-layer flakes, where the dephasing by a bath of paramagnetic defects is suppressed once the thickness falls below the bath radius $\rho^{-1/3}$ \cite{CluaProvost2026}. Spin transport among $\VB$ centers has also been measured under dynamical decoupling, and it is substantially slower in 3\,nm flakes than in the bulk \cite{Lee2026transport}; the decoupling refocuses the hyperfine detunings that gate the undriven exchange considered here, which should be slower still. Because $T_1$ of few-layer flakes is short at room temperature and recovers to the millisecond range when cooled \cite{CluaProvost2026}, the thickness test must be done at low temperature.

Tilting the field away from the $c$ axis, finally, tests the resonance condition directly, since only the component along $c$ enters Eq.~(\ref{eq:resonance}). A tilt of 30$^\circ$ leaves the zero-field rate unchanged and broadens the feature to $B_{1/2}=3.7$\,mT, and a tilt of 60$^\circ$ to 6.1\,mT, close to the $1/\cos\theta$ scaling of the resonance field (3.7 and 6.4\,mT), with the depth unchanged at 1.57--1.60; the scaling is that of the secular condition with $\gamma_eB\cos\theta$, and the 0.3\,mT shortfall at 60$^\circ$ is of the order of the resolution of the 0.5\,mT field grid from which $B_{1/2}$ is read, so we do not attribute it to the transverse Zeeman mixing that the full vector diagonalization of Sec.~III includes. The last two predictions, few-layer flakes and field tilt, use samples and fields that are already available in Refs.~\cite{Solanki2026,Melendez2026}. Together with the isotope and density trends, the thickness and tilt dependences provide tests of the proposed mechanism, since none of the single-center processes considered here depends on the thickness or on the field direction at fixed $|B|$ in the present model; alternative anisotropic mechanisms have not been calculated.

\section{Scope and limits of validity}
The model retains the physics that a phenomenological fit cannot represent. The pair-spectrum calculation retains the full single-center electron--nuclear Hamiltonian, and the ensemble calculation retains the electronic transverse splitting, the dipolar channels, secular nuclear shifts and annealed nuclear configurations, so the discrete nitrogen configurations that decide which pairs can exchange polarization are present from the outset rather than absorbed into an effective line width, which is the ingredient that separates $\VB$ from NV ensembles \cite{PelletMary2022}. All dipolar channels enter with exact matrix elements between the electronic eigenstates mixed by the transverse splitting, and the approach to zero field is treated without a secular truncation of the electronic problem. Irreversibility is not postulated: the pair rates are tied to measured coherence times and are checked against exact open-system dynamics of pairs with nuclei and of clusters of three and four spins. Every Hamiltonian parameter is a measured constant, a published calculated tensor or an adopted disorder distribution (Sec.~II); of the two bath rates adjusted at each temperature, the phonon part is fixed by the high-field data and the total background is fitted at the low-field plateau (Sec.~III).

The comparison with experiment is bounded first by the data. We use digitized values with enlarged uncertainties, and density, isotope composition and phonon rates come from different samples, so ranges rather than sample-specific numbers are reported. The field sweeps that resolve the feature were taken at 50 and 100\,K, where phonons already contribute a measurable share of the rate, and the model is valid below $\sim$30\,mT, away from the excited-state anticrossing.

On the methodological side, the ensemble kinetics is a rate description. The pairs with couplings above the homogeneous width equilibrate at the rate of their sink and are capped accordingly, which the cluster comparison shows to be accurate to about 10\%, and the nuclear configuration is re-sampled at every transfer, an annealed approximation that the mixing of the $|0\rangle$-manifold eigenstates supports for $^{14}$N more than for $^{15}$N. Nuclear-spin-mediated single-center channels \cite{Cholsuk2025}, the anticrossings, surface electric noise \cite{Zhou2026} and any inhomogeneity on scales beyond the simulation box are outside the present scope, and the last of these is where Sec.~IV.D suggests a possible origin of the stretched recovery at the reference density.

The height of the feature, unlike its width, is sample dependent in the model, since it is set by the density and by the fast-relaxing minority through $f\gamma_f$. In the sample of Ref.~\cite{Solanki2026} the zero-field excess persists to 225\,K, where $\Gamma(0)=71$\,ms$^{-1}$ at 224\,K against 41\,ms$^{-1}$ at 30\,mT and 200\,K, a gap that the 17\% growth of the 1.8\,T rate between the two temperatures does not close, whereas the micrometer-thick proton-irradiated flake of Ref.~\cite{Ru2026} shows a single-quantum rate of $42.6\pm0.9$\,ms$^{-1}$ at 300\,K that is flat between 0 and 11\,mT. Within the model the two observations would be reconciled by a much smaller $f\gamma_f$ or a lower density in the second sample, but the comparison is qualitative, since it crosses samples and temperatures and the 17\% change at 1.8\,T does not fix the low-field correction, and a density-controlled measurement on one sample is the way to settle it; the intra-center double-quantum rate reported in the same work is a separate channel, which does not enter $P_0$.

The density prior of 150\,ppm is the interaction-based value of Ref.~\cite{Gong2023}, obtained from the dipolar-limited coherence under dynamical decoupling and not from the charge model of the zero-field splitting, which has been found to overestimate the density by a factor of about five \cite{Lee2026transport}; Sec.~II of the SM gives the model at 27 and 68\,ppm, with and without refitting the sinks. The point-dipole coupling, finally, fails for sub-nanometer pairs, where exchange-type terms of meV size appear \cite{Hashemi2026}, and it is only approximate for the pairs at 1--2\,nm whose rates sit at the cap; exchange-dominated pairs are not modeled, their rarity limits their number, but the dipolar cap does not represent their physics. Replacing the point dipole by the tensor between two spin densities spread over the three first-shell nitrogens changes the flip-flop and double-quantum coefficients by 5--10\% at 1\,nm, by less than 5\% at 1.5\,nm and by less than 3\% beyond 2\,nm, the rate-weighted change in the ensemble is $\pm2$--3\%, and the 50\,K reference recomputed with the distributed tensor gives $\Gamma(0)=9.10\pm0.29$ and a plateau of $5.87\pm0.10$\,ms$^{-1}$ against 9.22 and 5.94 (SM, Sec.~III); pairs closer than 1\,nm are 0.2\% of all pairs within the cutoff. None of these limits enters the resonance condition itself, which follows from the measured hyperfine constants and the dipolar tensor; they set the precision of the quantitative comparison, not the existence of the mechanism, and each points to a controlled experiment that can test the theory directly.

\section{Conclusions}
We have shown that the low-field increase of the relaxation rate of $\VB$ ensembles in hBN follows from three measured facts, i.e., the nitrogen hyperfine constant, the common $c$ axis of all centers and the dipolar coupling at the implanted density, once the double-quantum channel is retained. Four quantitative results support this conclusion. First, the disorder-averaged pair spectrum exceeds its plateau by a factor of 7 at zero field in the secular limit, independently of the hyperfine constant, the isotope and the line width, and by 8.4 with the measured transverse splitting. Its half-width of 2.5\,mT is set by the $^{14}$N comb. Second, the golden-rule rates agree with exact pair dynamics to about 1\% in the weak-coupling regime, and the ensemble kinetics reproduces exact three- and four-center clusters to a few percent in the populations and to typically 10\% in the lifetimes, reaching 14\% for the closest pairs, and the series law $\Gamma^{-1}=W^{-1}+\gamma_f^{-1}$ describes the bottleneck of the sinks to 0.2\% in all regimes.

Third, an ensemble with 3\% of fast-relaxing centers accounts for the measured zero-field rates and plateaus at 15, 30, 50 and 100\,K, as well as for the position of the fall of the feature, with a sink rate that grows from 0.10 to 0.50\,$\mu$s$^{-1}$; its width, however, is 1--1.5\,mT narrower than measured (half-point 3.2 against $\approx$4.5\,mT). Dipolar transfer then supplies more than half of the zero-field rate at 50\,K. Fourth, the controls show that the feature is absent without the $S^+S^+$ term, reduced from a depth of 1.55 to 1.21 without the gated diffusion among slow centers, and deepened to 2.1 with unsaturated sinks. The width of the feature and the stretched recovery are the two observations the model does not reproduce at the reference density. At 150\,ppm, within the annealed transport model, the tested microscopic disorder is averaged over an estimated mixing length of 20--50\,nm and yields $\beta\approx0.9$ against the measured 0.6--0.8, which suggests inhomogeneity on larger scales of the background of the implanted layer; at 68\,ppm the averaging length is shorter and the refitted model gives 0.71--0.81, so the density of the measured samples decides between the two readings.

The description is valid below 30\,mT, away from the excited-state anticrossing, for layers thicker than a few nanometers and for densities at which the nearest pairs are weakly coupled, with the identity of the fast-relaxing centers represented effectively. Within this window the model makes predictions with the fitted rates held fixed. The feature narrows to 2.6\,mT in h$^{10}$B$^{15}$N without changing the zero-field rate, its relative depth is maximal near 150\,ppm, it is strongly suppressed in few-layer flakes at equal density (depth 1.08 at 1\,nm), and it broadens as $1/\cos\theta$ when the field is tilted, to 6.1\,mT at 60$^\circ$. A field sweep below 10\,mT on a few-layer flake, or at two tilt angles on the same flake, is therefore the decisive measurement. The neutron-irradiated h$^{10}$B$^{15}$N dose series of Ref.~\cite{Lacaze2026}, cooled to 15--50\,K, would test the isotope and density predictions in a single set of crystals. The implanted flakes of Refs.~\cite{Solanki2026,Gong2024} and the NV-probed samples of Ref.~\cite{Melendez2026} already provide the thickness series and the tilted geometry.

\begin{acknowledgments}
E.S.M. acknowledges financial support from Proyecto Interno USM 2026 PI\_LIR\_26\_12. J.M.F. thanks Universidad Central de Chile. J.R. thanks ``Estrategia de Sostenibilidad del Grupo de Magnetismo y Simulaci\'on de la Universidad de Antioquia'' a trav\'es del proyecto con c\'odigo ES84230022.
\end{acknowledgments}

\section*{Data Availability}
The programs used in this work are listed, with the physical model or algorithm that each one implements, in the Supplemental Material~\cite{SM}. The scripts, the configuration files, the tables and digitized data, as well as the stored relaxation curves, will be deposited in a public repository with a DOI and/or made available upon reasonable request.

\section*{AI-Use Disclosure}
The authors used Claude (Fable 5.1 and Opus 5.6, from Anthropic) to assist with the development of the simulation framework, validation code, data processing, figure preparation and language editing. The authors designed the study, checked all calculations, results and references, and take full responsibility for the content.

\bibliography{refs}
\end{document}